\documentclass[sigconf,screen,nonacm]{acmart}
\usepackage{booktabs}
\usepackage{multirow,float}
\usepackage{graphicx}
\usepackage{xcolor}
\usepackage{amsmath}
\usepackage{tikz}
\usetikzlibrary{fit,positioning}
\setcopyright{none}
\renewcommand\footnotetextcopyrightpermission[1]{}
\newcommand{\sys}{LatentDuet}

\newcommand{\C}{C}                                % cloud output of a chunk
\newcommand{\E}{E}                                % edge prediction of a chunk
\newcommand{\Q}{Q}
\newcommand{\kbps}{\,kbps}
\newcommand{\figtitle}[1]{\textbf{#1}}

\begin{document}

\title{LatentDuet: Streaming Autoregressive Video with Edge Generation and Cloud Corrections}

\author{Hao Zhou\texorpdfstring{\textsuperscript{1}}{}, Hongxin Zhang\texorpdfstring{\textsuperscript{2}}{}, Ziyang Xu\texorpdfstring{\textsuperscript{1}}{}, Chenhan Jin\texorpdfstring{\textsuperscript{1}}{}, Hao Qin\texorpdfstring{\textsuperscript{1}}{}, Shengze Xu\texorpdfstring{\textsuperscript{1}}{}, Tieyong Zeng\texorpdfstring{\textsuperscript{3}}{}}
\affiliation{
  \institution{\textsuperscript{1}The Chinese University of Hong Kong}
  \institution{\textsuperscript{2}Shanghai Jiao Tong University}
  \institution{\textsuperscript{3}Beijing Normal-Hong Kong Baptist University}
  \country{}
}
\renewcommand{\shortauthors}{Zhou et al.}

\begin{abstract}
Autoregressive video diffusion models now generate video chunk by chunk in real time.
The best of them need a data-centre GPU, so their output reaches the user as a pixel stream, and playback stalls whenever the network fails to deliver a chunk on time.
Small models that run on the user's device never stall, but their video is visibly weaker; and schemes that pair a small and a large model on one machine exchange internal state that is far too large to cross a network.
We present \sys, a split deployment in which a small edge model and a large cloud model generate the same stream.
\emph{The edge always generates the next chunk, and the cloud corrects it before it is shown}; both sides write the corrected chunk into their history.
A late correction then costs one chunk of edge-generated video instead of a stall.
Two findings make this practical.
The edge model that best predicts the cloud is a poor generator on its own, so we give these two roles separate low-rank adapters on one backbone.
And because the cloud can run a replica of the edge's predictor, it sends only a transform-coded residual, which needs 13--39\% fewer bits than the cloud's latent under the same codec.
With a 14B cloud model and a 1.3B edge model, \sys{} achieves a MUSIQ score of 71.4 at 1.25\,Mbps, compared with 71.5 for the cloud model. In replay over 86 cellular traces, assuming on-time cloud generation, edge fallback maintains uninterrupted playback, while chunk-wise H.264 streaming stalls for 17.8\% of session time.
\end{abstract}


\begin{teaserfigure}
\centering
\includegraphics[width=\textwidth]{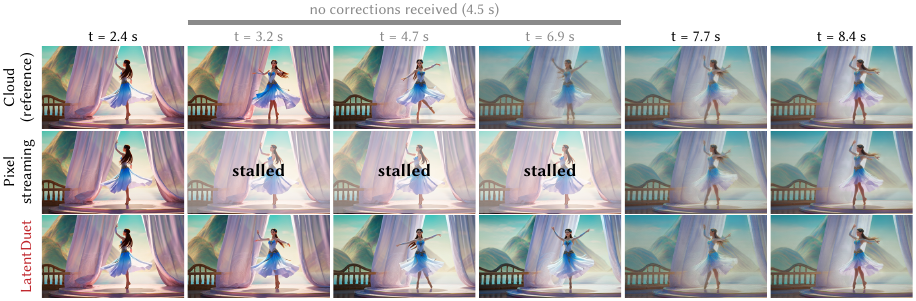}
\caption{\figtitle{A 4.5\,s network outage.} The pixel stream freezes on the last frame received (middle row). In the bottom row, \sys{} continues generating the dancer's movement on the edge and resumes applying cloud corrections when they arrive. The top row shows the cloud output given the displayed history. The middle row illustrates freezing with reference frames free of coding loss.}
\label{fig:teaser}
\end{teaserfigure}

\maketitle

\section{Introduction}
\label{sec:intro}

Causal, few-step video diffusion models~\cite{selfforcing,causvid} generate video autoregressively, one short chunk at a time, reusing a key--value (KV) cache of the frames generated so far.
Video generation thereby becomes a streaming workload: output is watched while it is produced, the prompt can change mid-stream, and every chunk has a playback deadline.
Interactive video, world models and live avatars are being built on this primitive.

\textbf{Cloud generation stalls.}
The best open models have about 14B parameters~\cite{wan,krea} and need a data-centre GPU.
The obvious deployment generates in the cloud and streams pixels with a video codec.
It delivers cloud quality, but it ties playback to the network: an interactive stream cannot buffer far ahead of the user's input, so a chunk that misses its deadline freezes the picture (Figure~\ref{fig:teaser}, middle row).
On the cellular traces we use, chunk-wise H.264 streaming with a lead of two chunks is stalled for 18\% of the session.

\textbf{Edge generation is weak, and existing hybrids are single-node.}
Models that fit a consumer GPU have about 1B parameters; they never stall, but their video is visibly weaker.
Recent work pairs a small and a large video model on one machine: the small model drafts and the large one verifies, refines or fills in anchors~\cite{sdvg_spec_decoding_ar_video,specwm,speculative_forcing}.
These schemes verify \emph{before} display and pass KV state or intermediate denoising states between the models.
Neither survives a wide-area link: the KV cache of one chunk is three orders of magnitude larger than its latent, a verdict can arrive late or not at all, and the device must show something in the meantime.

\textbf{This paper.}
We present \sys, a split deployment of autoregressive video generation across a network.
Our key idea is that \emph{the edge always generates the next chunk, and the cloud corrects it before it is shown}.
Both models generate the same stream from the same history: for every chunk the cloud sends a correction, the edge applies it to its own chunk, and both sides write the corrected chunk into their KV history.
A correction can be sent before its chunk is due, and if it is late, the edge displays its own chunk and moves on (Figure~\ref{fig:teaser}, bottom row).
Playback therefore never waits for the network; what the network decides is how close the picture is to the cloud model's.
Two questions remain: what the edge model should be, and what a correction should cost.

\textbf{A good predictor is a bad sampler (\S\ref{sec:design-split}).}
The edge model has two jobs.
When a correction arrives it is a \emph{predictor}, and only the size of the residual matters; when none arrives it is a \emph{sampler}, and its output is what the user sees.
Distilling the edge model to minimise residual bits lowers the bitrate by 7--34\%, but the result regresses to the mean of the cloud's output and, run alone, produces blurred video.
This is the rate--distortion--perception tradeoff~\cite{rdp_tradeoff} inside a streaming system.
\sys{} keeps one edge backbone with two low-rank adapters~\cite{lora}: one trained for rate, and one trained to continue the cloud's video during an outage, whose strength we cap because it trades closeness to the cloud against standalone quality.

\textbf{Send only what the edge got wrong (\S\ref{sec:design-loop}, \S\ref{sec:design-codec}--\ref{sec:design-ladder}).}
The cloud could simply send its latent for each chunk.
But the edge's prediction is a deterministic function of state that both sides hold, so the cloud can run a replica of the edge predictor beside its own model, as a video encoder embeds its decoder, and transmit only the quantized residual between the two.
With a training-free block DCT this costs 13--39\% fewer bits than the cloud's latent under the same codec, and levels that send a correction only every $k$-th chunk extend the ladder from 1.6 down to 0.16\,Mbps for a standard adaptive-bitrate controller.

One might expect such a loop to be fragile: it requires the edge and the cloud's replica to compute the same prediction on different hardware.
Between two GPUs of the same generation we find the replay bit-exact.
When the arithmetic does differ, the distilled predictor keeps the terminal mismatch near 3\% in the 15\,s test, and a short refresh after each outage, costing about 2\% of the bitrate, removes what the outage adds (\S\ref{sec:eval-drift}).

\textbf{Results.}
We evaluate \sys{} on a real heterogeneous pair, Krea Realtime 14B~\cite{krea} in the cloud and Self-Forcing 1.3B~\cite{selfforcing} on the edge, with MovieGen and VBench prompts and 86 cellular traces.
\begin{itemize}
\item \textbf{Cloud quality at video-call bitrates.} At 1.25\,Mbps corrected video is within 0.2 MUSIQ of the cloud model. Below about 1\,Mbps it is closer to the cloud's output than H.264 at the same bitrate; above about 1.3\,Mbps H.264 is closer, because the edge displays through a lightweight decoder. Edge prediction saves 13--39\% of the bits of the same codec applied to the cloud latent.
\item \textbf{Outages cost fidelity, not playback.} Across a 9.75\,s outage, mean per-chunk MUSIQ is 0.43 points below the cloud model; the sampler adapter brings outage chunks 23--28\% closer to the cloud's output; displayed fidelity is back at its pre-outage level within three chunks of corrections resuming.
\item \textbf{No stalls on cellular networks.} \sys{} never stalls and has a higher fidelity-based QoE than H.264 streaming of the cloud output in 92\% of sessions at the measured bandwidth (100\% at half of it, 70\% at twice).
\end{itemize}
These gains have different sources, and we separate them.
Stall-free playback comes from having the edge in the loop: a variant that sends the cloud's latent instead of a residual, with the same edge fallback, also never stalls and wins 89\% of sessions.
What the residual adds is efficiency, 13--39\% fewer bits at the same DCT quantization step, and with it a slightly higher level on the same link.
The cloud model is not real-time on our single GPU, the edge is real-time on an RTX~5090 with a margin of only 8\%, the network results are trace-driven, and we evaluate one model pair; \S\ref{sec:discussion} discusses these limits.

\section{Background and Motivation}
\label{sec:background}

\subsection{Chunked autoregressive video diffusion}
The models we consider~\cite{selfforcing,causvid,krea} work in the latent space of a 3D causal VAE~\cite{wan}.
A chunk is three latent frames, which decode to 12 pixel frames: 0.75\,s at 16\,fps and $832{\times}480$.
To generate chunk $m$, a causal transformer denoises Gaussian noise in a few steps while attending to a KV cache of earlier chunks; it then runs once more on the clean latent to append that chunk's keys and values.
Our edge configuration of the 1.3B model uses a nine-frame KV cache with three slots reserved for the initial sink frames and denoises in two steps.
It is the only configuration we found that is faster than real time on a consumer GPU (real-time factor 0.59 on an RTX~5090).
The cloud model is Krea Realtime 14B with four steps.
Both use the Wan~2.1 VAE, so a latent produced by one can be consumed by the other.

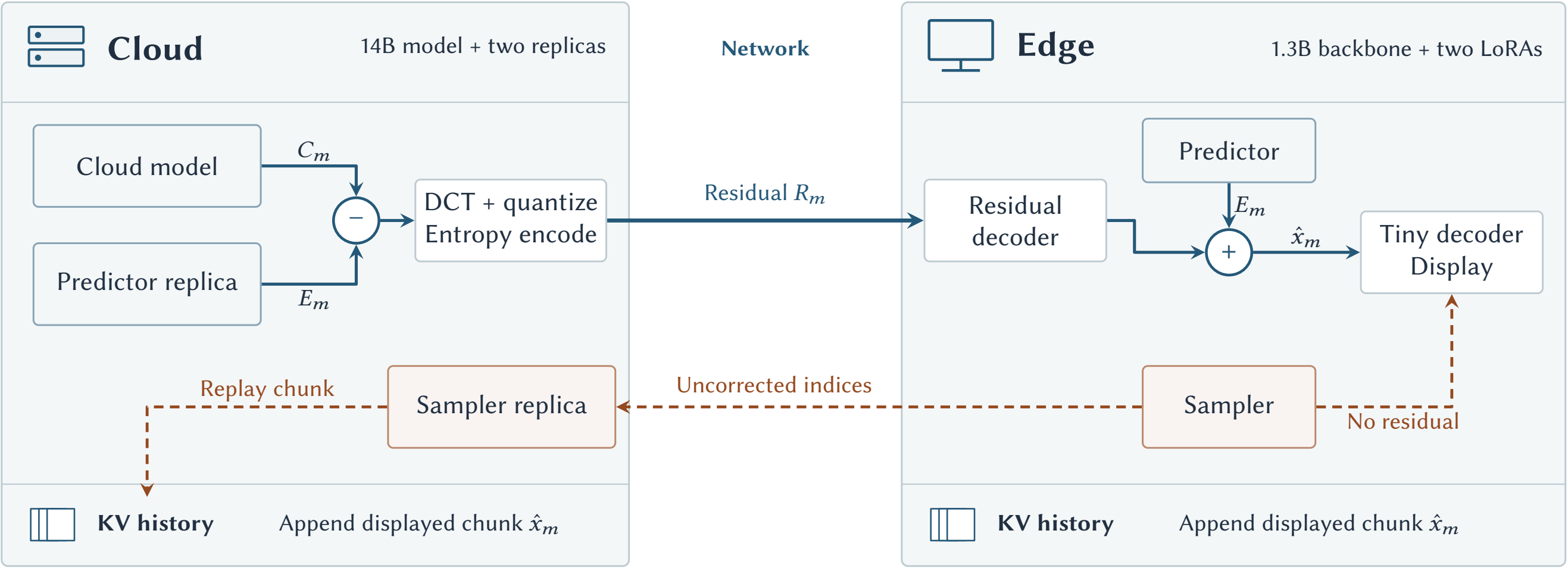
\begin{figure*}[t]
\centering
\def\figlang#1#2{#1}
\resizebox{\linewidth}{!}{% Shared by the English and Chinese manuscripts. The caller sets \figlang.
\begingroup
\definecolor{ldInk}{HTML}{202F40}
\definecolor{ldBlue}{HTML}{245878}
\definecolor{ldRust}{HTML}{95491F}
\definecolor{ldRule}{HTML}{BECBD1}
\definecolor{ldPanel}{HTML}{F4F7F8}
\begin{tikzpicture}[x=1mm,y=1mm,>=stealth, line join=round,
  font=\sffamily\fontsize{8.4}{10}\selectfont,text=ldInk,
  module/.style={draw=ldRule,fill=white,rounded corners=1.6pt,align=center,
                 line width=.55pt,minimum height=9mm,inner sep=1.3pt},
  compute/.style={module,draw=ldBlue!55,fill=ldBlue!5},
  fallback/.style={module,draw=ldRust!65,fill=ldRust!6},
  op/.style={circle,draw=ldBlue,fill=white,text=ldBlue,inner sep=0pt,
             minimum size=5mm,line width=.85pt,font=\bfseries\small},
  flow/.style={->,draw=ldBlue,line width=.95pt},
  replay/.style={->,draw=ldRust,line width=.9pt,dash pattern=on 3pt off 2pt},
  labeltext/.style={font=\sffamily\fontsize{7.5}{8.6}\selectfont,inner sep=1.2pt},
  heading/.style={anchor=west,inner sep=0pt,font=\sffamily\bfseries\fontsize{11}{12}\selectfont}]
% Deployment domains and local reconstruction histories.
\foreach \left/\right in {0/69,99/172}{
  \draw[draw=ldRule,fill=ldPanel,rounded corners=2pt,line width=.55pt]
    (\left,0) rectangle (\right,62);
  \draw[ldRule,line width=.4pt] (\left,51) -- (\right,51);
  \draw[ldRule,line width=.4pt] (\left,9) -- (\right,9);
}
% Server and device silhouettes give the two sides distinct visual anchors.
\foreach \y in {55,57.5}{
  \draw[draw=ldBlue,fill=ldBlue!8,rounded corners=.45pt,line width=.75pt]
    (3,\y) rectangle ++(6,1.8);
  \fill[ldBlue] (4,\y+.9) circle (.34mm);
}
\draw[ldBlue,line width=.85pt,rounded corners=.6pt] (102,55.7) rectangle (109,60);
\draw[ldBlue,line width=.85pt] (105.5,55.7) -- (105.5,54.5) (103.4,54.5) -- (107.6,54.5);
\node[heading] at (11.5,57) {\figlang{Cloud}{云端}};
\node[heading] at (111.5,57) {\figlang{Edge}{端侧}};
\node[labeltext,anchor=east] at (67,57) {\figlang{14B model + two replicas}{14B 模型及两个副本}};
\node[labeltext,anchor=east] at (170,57) {\figlang{1.3B backbone + two LoRAs}{1.3B 骨干及两个 LoRA}};
\node[labeltext,text=ldBlue,font=\sffamily\bfseries\footnotesize] at (84,57) {\figlang{Network}{网络}};
% The normal path runs left to right through the residual codec.
\node[compute,minimum width=25mm] (teacher) at (16,44) {\figlang{Cloud model}{云端模型}};
\node[compute,minimum width=25mm] (twin) at (16,31) {\figlang{Predictor replica}{预测器副本}};
\node[op] (diff) at (39,38) {$-$};
\node[module,minimum width=21mm] (encoder) at (56,38) {\figlang{DCT + quantize\\Entropy encode}{DCT 与量化\\熵编码}};
\draw[flow] (teacher.east) -| node[pos=.28,above,labeltext] {$C_m$} (diff.north);
\draw[flow] (twin.east) -| node[pos=.28,below,labeltext] {$E_m$} (diff.south);
\draw[flow] (diff) -- (encoder);
\node[module,minimum width=20mm] (unpack) at (111.5,38) {\figlang{Residual\\decoder}{残差解码}};
\draw[flow,line width=1.25pt] (encoder) -- node[above=1.2mm,labeltext,text=ldBlue]
  {\figlang{Residual}{残差} $R_m$} (unpack);
\node[compute,minimum width=19mm,minimum height=7mm] (predictor) at (135,45.7) {\figlang{Predictor}{预测器}};
\node[op] (add) at (135,34.5) {$+$};
\draw[flow] (unpack.east) -- ++(3,0) |- (add.west);
\draw[flow] (predictor) -- node[right,labeltext] {$E_m$} (add);
\node[module,minimum width=20mm] (display) at (159.5,34.5) {\figlang{Tiny decoder\\Display}{轻量解码器\\显示}};
\draw[flow] (add) -- node[above,labeltext] {$\hat{x}_m$} (display);
% Fallback remains local at playback time. Only indices return to the cloud.
\node[fallback,minimum width=25mm] (replay) at (55,17.5) {\figlang{Sampler replica}{采样器副本}};
\draw[replay] (replay.west) -- node[midway,above,labeltext,text=ldRust]
  {\figlang{Replay chunk}{回放未修正块}} (16,17.5) -- (16,7.6);
\node[fallback,minimum width=19mm] (sampler) at (135,17.5) {\figlang{Sampler}{采样器}};
\draw[replay] (sampler.west) -- node[pos=.70,above=1mm,labeltext,text=ldRust]
  {\figlang{Uncorrected indices}{未修正块的索引}} (replay.east);
\draw[replay] (sampler.east) -| node[pos=.32,below,labeltext,text=ldRust]
  {\figlang{No residual}{无残差}} (display.south);
% The histories are local to each endpoint. Identical labels encode that invariant.
\foreach \base in {0,99}{
  \begin{scope}[shift={(\base,0)}]
    \foreach \x in {3.2,4.1,5}{\draw[draw=ldBlue,fill=white,line width=.48pt]
      (\x,2.8) rectangle ++(3,3.5);}
    \node[labeltext,anchor=west] at (10,4.5) {\textbf{\figlang{KV history}{KV 历史}}};
    \node[labeltext,anchor=west] at (30,4.5) {\figlang{Append displayed chunk}{写入已显示的块} $\hat{x}_m$};
  \end{scope}
}
\end{tikzpicture}%
\endgroup}
\caption{\figtitle{Per-chunk correction and outage replay in \sys.} When a residual arrives on time (solid blue), the edge adds the decoded residual to its prediction and displays the reconstructed chunk. During an outage (dashed orange), the edge displays its sampler's chunk immediately. It later reports the chunk index so the cloud sampler replica can replay it. Both endpoints append the same reconstruction to their local KV histories. Each cloud replica takes 0.23\,s per chunk on the RTX PRO~6000.}
\label{fig:overview}
\end{figure*}

\subsection{What can cross the network?}
Three measurements on this model family bound the design.

\textbf{KV state cannot be shipped.}
The KV cache of one chunk is 1440 times the size of its latent (0.86\,GB for the 1.3B model).
A handoff between devices must send a latent or pixels, and the receiver must recompute the KV entries, at about a fifth of a chunk's compute.

\textbf{The edge decoder sets a fidelity floor.}
The full VAE decoder takes 463\,ms per chunk on an RTX~5090 and cannot run in real time beside the generator.
A tiny decoder (TAEHV~\cite{taehv}) takes 40\,ms, but its output differs from the full decoder's by LPIPS~$\approx0.035$ even for a lossless latent.
Any scheme that displays through it inherits this floor on reference-based fidelity; no-reference quality is unaffected (MUSIQ 70.6 vs.\ 71.1).

\textbf{A latent is not cheaper than pixels, but chunked pixels flicker.}
A uniformly quantized latent, even decoded with the full VAE, beats H.264 at equal bitrate only above about 1\,Mbps.
However, a pixel stream delivered chunk by chunk must be decodable chunk by chunk, so every chunk starts with a key frame.
At 0.5--0.9\,Mbps such a stream has a frame-difference jump at chunk boundaries of 1.4--1.7 times that of the source, against 1.06--1.13 for a quantized latent.

\subsection{Why not inject cloud chunks into the edge's history?}
The direct way to combine the models is to let the edge generate freely and, when a cloud chunk arrives, substitute it into the edge's history.
We tested this with a proxy pair.
It helps only if the cloud chunk for position $j$ arrives before the edge generates $j{+}1$: replacing history two or more chunks old leaves the next chunk as far from the cloud as with no injection at all (LPIPS 0.487 vs.\ 0.483), because a chunk is dominated by its immediate predecessor.
And when it helps, it produces a visible discontinuity at the chunk boundary (jump ratio 1.79).
A correction to the past is both too late and too abrupt.
\sys{} therefore corrects chunks that have not been displayed yet.

\section{Design}
\label{sec:design}

Figure~\ref{fig:overview} shows \sys.
We first describe the loop that keeps the two sides on one history (\S\ref{sec:design-loop}), which is what lets playback continue without the network, and then three observations that shape the edge models, the codec and the rate ladder.

\subsection{One history, corrected chunk by chunk}
\label{sec:design-loop}

\textbf{Shared randomness.}
A few-step diffusion sampler is a deterministic function of its conditioning, its KV history, the initial noise and the noise re-injected between steps.
Cloud and edge derive all noise from a session seed, generated on the CPU so that it does not depend on the GPU.
Given the same history, the cloud can therefore reproduce the edge model's output by running the same weights; we call this copy the \emph{replica}.

\textbf{The loop.}
Both sides hold the same history of reconstructions $\hat{x}_{<m}$.
For chunk $m$ the cloud computes its own output $\C_m$ with the large model, and its task is to make the edge hold a reconstruction $\hat{x}_m$ close to $\C_m$ before the chunk is displayed.
Both sides then append $\hat{x}_m$, not $\C_m$, to the KV histories of every model they run, and the next chunk starts from a common state again.
Because the edge shares the history, it can generate chunk $m$ itself at any time; this, and nothing about how the correction is coded, is why playback never has to wait.
Because corrections apply to chunks that have not been displayed, the picture never changes retroactively.

\textbf{What to send.}
The cloud could send $\Q(\C_m)$, and the edge would need no model of its own for corrected chunks.
But with the replica the cloud also knows the edge's prediction $\E_m$, so it sends $R_m=\Q(\C_m-\E_m)$; the edge computes $\E_m$ itself and both sides form $\hat{x}_m=\E_m+\Q^{-1}(R_m)$.
This is the closed-loop prediction of a hybrid video codec~\cite{h264_overview}: the predictor is driven by reconstructions that both ends hold, so quantization error does not accumulate, and the residual for chunk $m$ can be produced as soon as $\hat{x}_{m-1}$ is fixed, ahead of the edge needing it.
The residual costs 13--39\% fewer bits than $\Q(\C_m)$ at the same DCT quantization step (\S\ref{sec:eval-rate}).

\textbf{Outage.}
If $R_m$ has not arrived when chunk $m$ is due, the edge displays a self-generated chunk and appends it to its history.
It reports the indices of uncorrected chunks; the cloud regenerates them with the sampler replica, appends them to its histories and resumes sending residuals.
Residuals computed against a history the edge no longer has are discarded.
An outage thus costs the replica's compute for the missed chunks and one round trip of feedback.

\textbf{Refresh.}
If the edge's arithmetic differs from the replica's, $\E_m$ differs slightly on the two sides and the difference re-enters through the history.
A \emph{refresh} chunk carries $\Q(\C_m)$ instead of a residual, so both sides hold the identical $\hat{x}_m$ whatever their predictors computed.
The edge window spans nine latent frames, or three chunks of three frames each. The cache reserves three of its nine frame slots for the stream's initial sink frames. Three consecutive refresh chunks cover one window duration and replace its rolling history while the sink frames stay fixed.
\sys{} sends this refresh after every outage, because self-generated chunks are where mismatch grows fastest (\S\ref{sec:eval-drift}); it adds about 2\% to the bitrate of a stream with one outage.
Between devices that compute identically, as the two GPUs we tested do, it is not needed.

\subsection{Insight 1: a good predictor is a bad sampler}
\label{sec:design-split}

The edge model appears in the loop in two roles.
As a \emph{predictor} its output is never displayed; only the entropy of $\C_m-\E_m$ matters.
As a \emph{sampler}, during an outage, its output is displayed and becomes history.

\textbf{Rate-aware distillation.}
We fine-tune the edge model to predict the cloud model.
With shared randomness every (prompt, seed, chunk) has a deterministic target $\C_m$, so the student can be regressed onto it sample by sample.
We generate $\C$ for 971 training prompts and train the student, conditioned on the teacher's previous chunks, to minimise $\lVert\C_m-\E_m\rVert_1/q$, a differentiable proxy for the code length of the quantized residual.
The student is the edge model with a rank-64 LoRA (87.5M trainable parameters); inference cost is unchanged.
It lowers the residual rate by 7--34\% (\S\ref{sec:eval-rate}).

\textbf{The conflict.}
A regression towards the cloud output converges to its conditional mean.
Used as a sampler, the distilled model generates low-detail video: standalone MUSIQ falls from 68 to 25 and the high-frequency energy of its latents to a fifth of the cloud's.
Lower distortion and perceptual quality pull in opposite directions~\cite{rdp_tradeoff}.

\begin{figure}[t]
\centering
\includegraphics[width=\columnwidth]{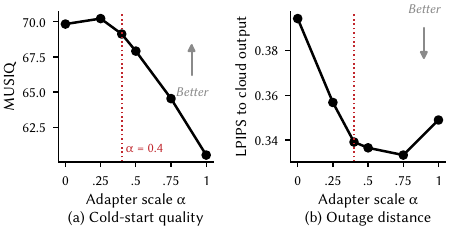}
\caption{\figtitle{Predicting and sampling trade off.} Scaling the sampler adapter moves outage chunks closer to the cloud but lowers standalone quality; most of the closeness is gained by $\alpha=0.4$ (dotted). Eight held-out teacher videos.}
\label{fig:alpha}
\end{figure}

\textbf{Two adapters.}
\sys{} runs the distilled predictor for $\E_m$ and a separate sampler for uncorrected chunks; each keeps its own KV cache, updated with the same $\hat{x}_m$, and the cloud replicates both.
The second cache costs the edge one extra history write per chunk (\S\ref{sec:eval-drift}).
The base model is a safe sampler, but it was trained to generate plausible video, not to continue the cloud model's video.
We therefore train a second LoRA for the outage case: the student continues from the teacher's history for several chunks, under an $L_1$ loss on the latent, LPIPS on decoded frames and a term that preserves high-frequency energy.
Fully applied, this adapter also drifts towards the mean.
Writing the sampler weights as $W_0+\alpha\,\Delta W$, Figure~\ref{fig:alpha} shows that the adapter scale $\alpha$ traces a continuous tradeoff: the distance to the cloud during an outage falls quickly up to $\alpha\approx0.4$ and little beyond, while cold-start quality falls beyond $\alpha=0.25$.
We use $\alpha=0.4$ for chunks generated after at least one corrected chunk, and $\alpha=0$ when there is no cloud history at all.
The edge stores one backbone and two adapters.

\subsection{Insight 2: the residual is not white}
\label{sec:design-codec}

The residual $\C_m-\E_m$ is a 16-channel latent of $3{\times}60{\times}104$ elements.
Spatially adjacent elements are correlated (0.54--0.60) and the distribution is heavy-tailed (kurtosis 8.3), so coding each element independently wastes bits.
We apply an orthonormal $4{\times}4$ block DCT in the two spatial dimensions, quantize the coefficients uniformly with step $q$, and entropy-code each of the 16 frequencies with its own adaptive table.
The transform is training-free and reproducible in integer arithmetic, which matters because both ends must decode identical values.
Refresh chunks use the same codec on $\C_m$.
We also tried a learned hyperprior codec~\cite{hyperprior} conditioned on $\E_m$; at these rates (1--4 bits per element) it did not beat the DCT and blurred the reconstruction, so we do not use it.

\begin{figure*}[t]
\centering
\includegraphics[width=\textwidth]{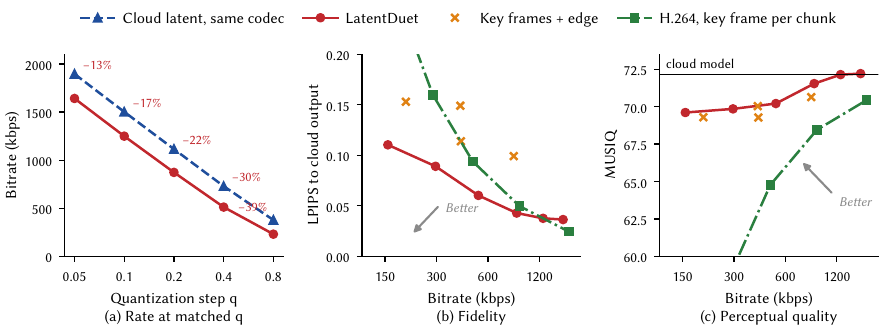}
\caption{\figtitle{Rate, fidelity and quality.} (a) At every quantization step the residual costs 13--39\% less than the cloud latent under the same codec (32 prompts). (b, c) Below about 1\,Mbps \sys{} is closer to the cloud's output than H.264 and loses far less perceptual quality; its two lowest points are skip levels. Key frames use the base edge model between anchors. In (b, c), \sys{} and key frames use 16 prompts. H.264 uses 32 prompts, with its measured MUSIQ loss plotted relative to the 16-prompt cloud mean.}
\label{fig:rd}
\end{figure*}

\subsection{Insight 3: at low rates, skip in time}
\label{sec:design-ladder}

Steps $q\in\{0.05,0.1,0.2,0.4\}$ give levels from about 1.6 to 0.5\,Mbps.
Below that, a coarser step degrades the picture sharply: $q=0.8$ loses 5.8 MUSIQ relative to $q=0.4$ on the 16-prompt low-rate subset.
A \emph{skip-$k$} level instead sends a residual for every $k$-th chunk and lets the sampler generate the others, exactly as in an outage except that the cloud knows in advance and needs no feedback.
Skip-4 at $q=0.4$ uses 36\% fewer bits than $q=0.8$ with 5.2 points higher MUSIQ (\S\ref{sec:eval-rate}).
The ladder is thus four steps, skip-2 and skip-4 at $q=0.4$ (0.30 and 0.16\,Mbps), and a zero-rate level.
An adaptive-bitrate controller on the cloud picks a level per chunk from a throughput estimate; any standard controller applies.

\section{Evaluation}
\label{sec:eval}

We measure corrected video quality and bitrate, trace recovery across outages, and compare playback on recorded cellular links. Supplementary Tables~2--5 give the underlying operating points and paired outage measurements.

\subsection{Setup}
\label{sec:eval-setup}

\textbf{Models.}
The cloud model is Krea Realtime 14B~\cite{krea} with four denoising steps; the edge model is Self-Forcing 1.3B~\cite{selfforcing} with two steps, a nine-frame window with three slots reserved for sink frames.
Both use the Wan~2.1 latent space at $832{\times}480$, 16\,fps, with 0.75\,s chunks, and the edge displays through TAEHV~\cite{taehv}.
The main model experiments use one RTX PRO~6000 for both roles, except the cross-device replay and the edge timings of \S\ref{sec:eval-drift}, which use an RTX~5090 in a second machine.

\textbf{Prompts.}
Main results use 32 prompts taken at equal intervals from MovieGen~\cite{moviegen}, seven chunks (5.25\,s) each, with one seed shared by all methods; comparisons with more variants use 16 of them.
Generalization uses 16 prompts from VBench~\cite{vbench}; long runs use 8 prompts and 20 chunks (15\,s).
The remaining 971 MovieGen prompts form the distillation set.

\textbf{Metrics.}
\emph{Bitrate} is the empirical entropy of each chunk's quantized symbols.
A range coder~\cite{constriction} that also transmits its probability tables produces 1.3--2.9\% more bytes than the entropy estimate per stream across 56 recorded streams and decodes every symbol exactly.
\emph{Fidelity} is the LPIPS~\cite{lpips} between what the edge displays and what the cloud model would display for the same chunk given the same history (decoded with the full VAE).
We do not measure distance to a cloud-only run: generation is chaotic in its history, so two runs that differ by a small quantization error diverge into different, equally valid videos within a few chunks.
\emph{Quality} is no-reference MUSIQ~\cite{musiq} on full-VAE decodes; through the edge decoder every score, the cloud's included, is about 0.5 lower and the differences are unchanged.
\emph{Boundary jump} is the frame difference across chunk boundaries relative to that within chunks, normalised by the cloud-only video.
Video comparisons use paired bootstrap 95\% confidence intervals over prompts. For QoE differences we resample matched sessions (trace and offset).

\textbf{Baselines.}
\emph{Pixel streaming} encodes the cloud video with x264 in low-latency mode with a key frame per chunk, so that each chunk is decodable on arrival.
\emph{Cloud latent, same codec} sends $\Q(\C_m)$ with our DCT codec and no edge prediction; it isolates what prediction contributes to the rate.
In the network evaluation we also give it our edge fallback (\emph{cloud latent + edge}), which makes it \sys{} without the residual.
\emph{Key frames + edge} adapts anchor-based drafting~\cite{ecovideo} to streaming: the cloud latent is sent for every $k$-th chunk and the base edge model generates the rest.
Paired comparisons use the same prompts and seeds. H.264 encodes the cloud video directly. Figure~\ref{fig:rd} identifies the prompt sets for its aggregate curves.

\begin{figure*}[t]
\centering
\includegraphics[width=0.86\textwidth]{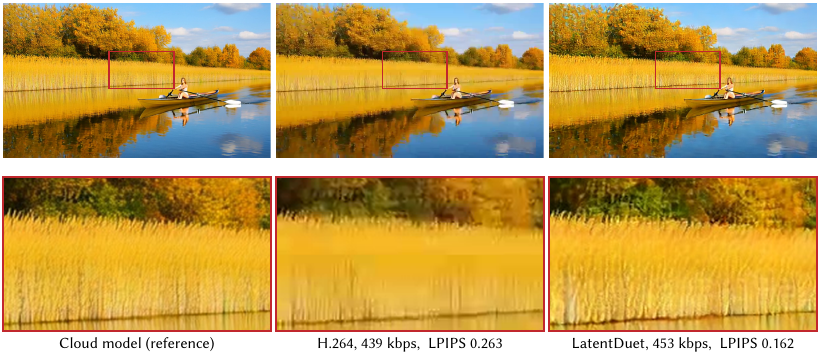}
\caption{\figtitle{The same frame at similar bitrates.} In the enlarged crop, H.264 at 439\,kbps blurs the reeds into a band of color. With $q=0.4$ at 453\,kbps, \sys{} preserves more of the individual stalks. LPIPS is averaged over the clip against the cloud reference. H.264 uses the highest quality setting within the bitrate of \sys{}.}
\label{fig:quality}
\end{figure*}

\subsection{Corrected video matches the cloud model}
\label{sec:eval-rate}

\textbf{Where the bitrate saving comes from.} Across five matched DCT quantization steps, prediction saves 13--39\% (Figure~\ref{fig:rd}(a)). Direct scalar coding would suggest a larger saving of 28--62\% because the full latent benefits more from the transform. Even with channel decorrelation and an $8\times8$ DCT, prediction saves 8--33\%. At a fixed step, distillation cuts residual rate by 7--34\%, and applying the DCT to the same residual saves a further 9--30\% (Supplementary Table~2).

\textbf{Fidelity reaches the edge decoder's floor.}
For $q\le0.2$ same-history LPIPS is 0.042--0.048, the floor of the tiny decoder (\S\ref{sec:background}); with the full VAE the same reconstruction at $q=0.1$ is at 0.005.
MUSIQ is 71.4 at $q=0.1$ (1.25\,Mbps) against 71.5 for the cloud model, and the boundary jump ratio is 1.00--1.03.

\textbf{Against H.264, \sys{} wins below about 1\,Mbps.}
Figure~\ref{fig:rd}(b) plots fidelity against bitrate.
At 0.5\,Mbps \sys{} has an LPIPS of 0.060 where H.264 has about 0.09, and Figure~\ref{fig:quality} illustrates this difference on lakeside reeds.
Above about 1.3\,Mbps H.264 is closer to the cloud video: its fidelity keeps improving with rate, while ours stops at the decoder floor.
In perceptual quality (Figure~\ref{fig:rd}(c)) \sys{} is ahead over the whole range, losing about 2.5 MUSIQ at 0.16\,Mbps where H.264 loses more than 7 at 0.5\,Mbps.

\textbf{Isolating anchor cost.} Key frames and skip levels differ in both anchor coding and the sampler between anchors. With the same sampler at $k=4$, $q=0.4$, LPIPS is nearly identical (0.1103 vs.\ 0.1104). The residual reduces average rate from 199 to 156\kbps{} over seven chunks, saving 21.6\% [17.9, 25.5]. The first anchor, with no history, saves 1.6\%, whereas the later anchor saves 38.6\% [31.9, 45.5].

\subsection{Outages cost fidelity, not quality or playback}
\label{sec:eval-outage}

\begin{figure}[t]
\centering
\includegraphics[width=\columnwidth]{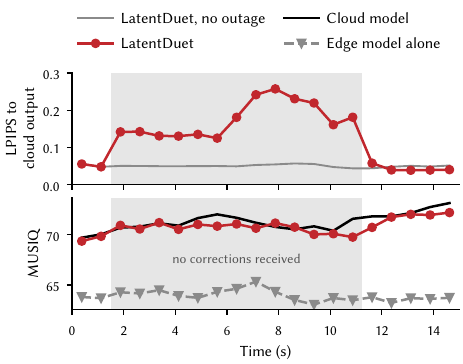}
\caption{\figtitle{A 9.75\,s outage.} Without corrections the content drifts from the cloud's (top) while mean per-chunk MUSIQ is 70.68, compared with 71.11 for the cloud and 64.06 for the edge alone (bottom); fidelity recovers once corrections resume. 8 prompts, $q=0.1$.}
\label{fig:longoutage}
\end{figure}

\textbf{Content and recovery.} Across the 13 uncorrected chunks in Figure~\ref{fig:longoutage}, the mean MUSIQ deficit is 0.43 points and the largest single-chunk deficit is 1.83. Content drifts further: same-history LPIPS peaks at 0.26, then returns to 0.04--0.06 after corrections resume. The first recovered residual costs 1291\kbps{}, close to the uninterrupted stream's 1319\kbps{} average. In the separate 4.5\,s outage with matched arithmetic and no refresh, displayed LPIPS is 0.098, 0.080 and 0.044 in the first three recovered chunks (pre-outage range 0.048--0.055). The first residual already corrects the latent. Temporal decoder state may explain the slower visual recovery.

\textbf{The sampler adapter brings outage chunks closer to the cloud.}
Supplementary Figure~S1 compares the sampler at $\alpha=0.4$ with the base sampler under the same predictor.
Uncorrected chunks are 23\% closer to the cloud's output in a three-chunk outage (LPIPS 0.158 to 0.122) and 28\% in a five-chunk outage (0.166 to 0.118), for 29 and 30 of 32 prompts.
MUSIQ does not change significantly.
The boundary jump rises by 5--7\%, which is significant but small.

\textbf{Cold start keeps the base sampler.}
With no cloud history at all, $\alpha=0.4$ lowers MUSIQ by 2.8 on the evaluation prompts, so \sys{} uses $\alpha=0$ there (Figure~\ref{fig:alpha}).
The distilled predictor is the far end of the same curve: used as a sampler it is 31\% \emph{further} from the cloud during an outage, because its blur compounds through the history.

\subsection{The distilled predictor does not amplify drift}
\label{sec:eval-drift}

\textbf{Exact replay.} An independent edge implementation on the cloud GPU reconstructed all 224 chunks in 32 streams exactly. An RTX~5090 on a second machine then replayed 56 streams recorded on the RTX PRO~6000, including outage and recovery runs. All 704 chunks matched bit for bit. Both devices use the same GPU generation and PyTorch build.

\begin{figure}[t]
\centering
\includegraphics[width=\columnwidth]{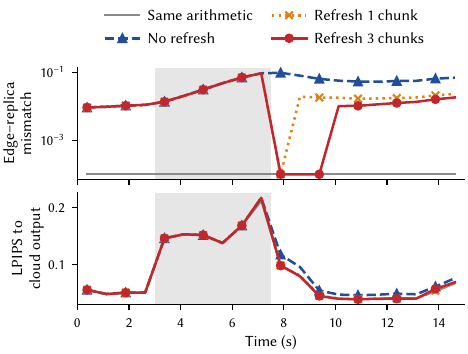}
\caption{\figtitle{Outage and recovery under mismatched arithmetic.} Mismatch grows tenfold while the edge generates alone (shaded). A refresh of three chunks after the outage returns mismatch to its pre-outage range at 1.8\% more bits; displayed fidelity is back at its pre-outage level from the third chunk. 8 prompts, $q=0.1$.}
\label{fig:recover}
\end{figure}

\textbf{Kernel mismatch and recovery.} With a different attention kernel at the edge and no refresh, base-predictor mismatch grows from 0.047 to 0.94 over 15\,s. Distillation limits the terminal mismatch to 3.05\% (Supplementary Figure~S2). During a 4.5\,s outage the sampler's mismatch grows tenfold and remains near 0.06 after delivery resumes. One refresh restores displayed fidelity. Three consecutive refreshes also return mismatch to its pre-outage range of 0.01--0.02, at 901 versus 885\kbps{} (+1.8\%, Figure~\ref{fig:recover}). Actual coded rates, including probability tables, are 922\kbps{} for the refreshed outage stream and 1349\kbps{} for uninterrupted delivery.

\textbf{The edge is real-time, narrowly.}
On the RTX~5090 a corrected chunk takes 0.64\,s, for the prediction and one history write in each of the two caches, and decoding it for display 0.05\,s, against a chunk duration of 0.75\,s.
A fallback chunk takes the same when the edge knows that no residual is coming, as it does at skip levels: it runs the sampler instead of the predictor, and every reconstruction stays bit-exact.
If the edge must compute both the prediction and the fallback, the chunk takes 0.96\,s and misses its deadline.
The second cache accounts for about 0.16\,s per chunk; the corresponding single-model timing is about 0.47\,s.

\subsection{No stalls, and a higher QoE in most sessions}
\label{sec:eval-qoe}

\begin{figure}[t]
\centering
\includegraphics[width=\columnwidth]{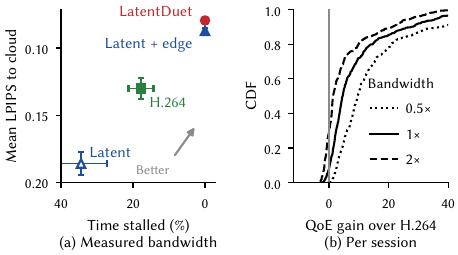}
\caption{\figtitle{Cellular traces.} (a) Schemes with an edge model never stall and are on average closer to the cloud video than H.264 streaming, which is stalled 18\% of the time; the residual moves \sys{} a little further than the cloud latent with the same edge fallback (430 sessions; bars show means $\pm 1.96$ session-level standard errors; the hollow marker has no edge model). (b) Per-session QoE gain over H.264: \sys{} wins 100\%, 92\% and 70\% of sessions at $0.5\times$, $1\times$ and $2\times$ the measured bandwidth.}
\label{fig:qoe}
\end{figure}

\begin{table}[t]
\caption{\figtitle{Each component adds sessions; the edge fallback adds most.} Sessions (of 430) with a higher fidelity-based QoE than H.264 streaming, and mean QoE at the measured bandwidth (H.264: $-17.7$). The last row removes prediction from the full system.}
\label{tab:qoe}
\centering\small\setlength{\tabcolsep}{3.5pt}
\begin{tabular}{lrrrr}
\toprule
 & \multicolumn{3}{c}{Sessions won} & QoE \\
Bandwidth scale & $0.5\times$ & $1\times$ & $2\times$ & $1\times$ \\
\midrule
Base predictor, base sampler & 319 & 217 & 183 & $-12.0$ \\
+ distilled predictor        & 394 & 340 & 245 & $-10.9$ \\
+ sampler adapter            & 415 & 357 & 262 & $-9.6$ \\
+ DCT residual               & 430 & 395 & 304 & $-8.4$ \\
+ skip levels (\sys)         & 430 & 396 & 302 & $-8.2$ \\
\midrule
Cloud latent + edge          & 430 & 382 & 278 & $-8.9$ \\
\bottomrule
\end{tabular}
\end{table}

\textbf{Method.}
We simulate 430 sessions of 120\,s on 86 Norwegian HSDPA commute traces~\cite{hsdpa}, five random offsets each.
Median per-chunk throughput is 821\kbps, and 20\% of chunks see less than 100\kbps.
Because the stream is interactive, the sender may lead playback by at most $B=2$ chunks; the round-trip time is 80\,ms.
All schemes share one deadline-aware controller with a harmonic-mean throughput estimate.
Pixel streaming freezes when a chunk is late.
\sys{} does not: a late residual turns that chunk and the next into fallback chunks.
\emph{Cloud latent + edge} is \sys{} without prediction: each level sends the cloud latent under the same codec, or an anchor chunk at skip levels, at its measured rate, which is 16--42\% above the residual's; quality, fidelity, fallback and controller are unchanged.
The simulator uses the 32-prompt quality ladder. For skip levels it transfers the measured change from $q=0.4$ on the matched 16-prompt subset. Coded latent rates include a 2\% allowance for probability tables.
QoE follows the linear form used in adaptive streaming~\cite{mpc_abr,pensieve}: mean per-chunk quality, minus $\mu=30$ times the stall time per chunk, minus the mean quality change between chunks, where quality is $-100\times$LPIPS or the signed MUSIQ difference from the cloud reference.

\textbf{Playback and fidelity.}
At measured bandwidth H.264 stalls for 17.8\% of session time. Both edge-fallback schemes maintain playback (Figure~\ref{fig:qoe}). With \sys{}, 24.5\% of chunks use fallback, including 8.8\% of all chunks deliberately skipped. The full-latent control falls back on 27\%. Table~\ref{tab:qoe} shows how each component changes the session win count. As bandwidth rises, H.264 stalls less and benefits from its higher steady-state fidelity.

\textbf{What prediction adds.}
At measured bandwidth the full-latent control captures 92\% of the mean QoE gain over H.264. In a direct comparison \sys{} wins 374 of 430 paired sessions, ties 29, and improves mean QoE by 0.77 (95\% CI [0.72, 0.82]). When quality is measured by MUSIQ, \sys{} beats H.264 in every session at all three bandwidths. The fidelity result is sensitive to the reference. If a fallback chunk is compared with an independent cloud-only run, the win rate against H.264 at measured bandwidth falls to 21\%.

\subsection{Generalization and ablations}
\label{sec:eval-general}

\textbf{Unseen prompts.}
Neither adapter saw VBench prompts during distillation.
On 16 of them \sys{} needs 1240\kbps{} at $q=0.1$ and 501 at $q=0.4$, with mean per-prompt savings of 20.4\% [18.1, 22.8] and 38.1\% [34.6, 42.3] relative to the undistilled, untransformed system.
The same-codec saving of prediction is 17.1\% and 31.1\% (MovieGen: 17\% and 30\%); MUSIQ is 71.95 and 70.49 (cloud 72.23); and outage chunks are 17.6\% and 27.0\% closer to the cloud with the sampler adapter.

Across three predictor seeds, rate savings at $q=0.1$ range from 11.1\% to 11.4\%. The supplementary material reports the loss, data-size and sampler ablations, including the motion-detail penalty that MUSIQ can miss.

\section{Discussion and Limitations}
\label{sec:discussion}

\textbf{Compute deadlines.} On the RTX PRO~6000 the 14B model takes 3.20\,s per 0.75\,s chunk. Its two replicas cost 0.23\,s each. Generation runs offline for our evaluation, and the network simulation assumes a cloud that meets the deadline. The RTX~5090 edge takes 0.69\,s when it knows which adapter to run. Preparing both paths takes 0.96\,s. A live scheduler must choose early enough to preserve the measured margin.

\textbf{Interpreting QoE.} Our trace replay uses a fixed RTT and omits packet loss and TCP dynamics. The 92\% win rate falls to 21\% under a cloud-only fidelity reference. Neither metric establishes how viewers value a substituted chunk versus a freeze. Prompts are fixed within sessions, and motion decreases during long fallback runs.

\textbf{Generality.} We test one pair of models sharing a VAE and two GPUs of the same generation. The tiny decoder limits corrected-frame fidelity. Different cloud models require new teacher data, and lower-precision devices or streams longer than 15\,s may need more frequent history refreshes.

\section{Related Work}
\label{sec:related}

\textbf{Collaborative generation.} Speculative decoding~\cite{specdec} motivates single-server video systems that draft, verify, or selectively refine content~\cite{sdvg_spec_decoding_ar_video,specwm,speculative_forcing,spec_sampling_interactive_video}. A network deadline changes what a draft must provide: the device may have to display it before verification. Hybrid SD and EC-Diff partition image denoising~\cite{hybrid_sd,ec_diff}. EcoVideo selects cloud key frames and refines them locally~\cite{ecovideo}, motivating our anchor baseline. Streaming adds the requirement to reconstruct causal history after a missed correction. SlackServe schedules cloud-side generation~\cite{slackserve}, while MobileWan studies local inference~\cite{mobilewan}.

\textbf{Prediction and transport.} Hybrid codecs predict from reconstructed history~\cite{h264_overview}. Neural codecs learn transforms and entropy models~\cite{dcvc,hyperprior}, and generative codecs synthesize detail at low rates~\cite{gnvc_vd,unigvc}. Gemino reconstructs high-resolution video from a low-resolution stream~\cite{gemino}. Our receiver also generates chunks during outages. Kahawai sends a delta over a client-rendered frame in cloud gaming~\cite{kahawai}. Diffusion generation additionally requires synchronizing noise and replaying the displayed history. CacheGen compresses KV state for language models~\cite{cachegen}; the size of video KV state motivates exchanging latent corrections here. Adaptive streaming controllers~\cite{mpc_abr,pensieve,puffer_fugu} can use the resulting rate ladder.

\section{Conclusion}
\sys{} makes playback independent of the arrival of cloud corrections. A local sampler continues the stream during an outage, while a separate predictor reduces residual bitrate by 13--39\%. Across 86 cellular traces, edge fallback accounts for most of the QoE gain over pixel streaming. Prediction adds a further gain at the same playback deadline.

\clearpage
\bibliographystyle{ACM-Reference-Format}
\bibliography{refs,refs_arxiv}


\begin{thebibliography}{34}

%%% the Web address.

\ifx \showCODEN    \undefined \def \showCODEN     #1{\unskip}     \fi
\ifx \showDOI      \undefined \def \showDOI       #1{#1}\fi
\ifx \showISBNx    \undefined \def \showISBNx     #1{\unskip}     \fi
\ifx \showISBNxiii \undefined \def \showISBNxiii  #1{\unskip}     \fi
\ifx \showISSN     \undefined \def \showISSN      #1{\unskip}     \fi
\ifx \showLCCN     \undefined \def \showLCCN      #1{\unskip}     \fi
\ifx \shownote     \undefined \def \shownote      #1{#1}          \fi
\ifx \showarticletitle \undefined \def \showarticletitle #1{#1}   \fi
\ifx \showURL      \undefined \def \showURL       {\relax}        \fi
% invisible to TeX
\providecommand\bibfield[2]{#2}
\providecommand\bibinfo[2]{#2}
\providecommand\natexlab[1]{#1}
\providecommand\showeprint[2][]{arXiv:#2}

\bibitem[Ball{\'e} et~al\mbox{.}(2018)]%
        {hyperprior}
\bibfield{author}{\bibinfo{person}{Johannes Ball{\'e}}, \bibinfo{person}{David
  Minnen}, \bibinfo{person}{Saurabh Singh}, \bibinfo{person}{Sung~Jin Hwang},
  {and} \bibinfo{person}{Nick Johnston}.} \bibinfo{year}{2018}\natexlab{}.
\newblock \showarticletitle{{Variational Image Compression with a Scale
  Hyperprior}}. In \bibinfo{booktitle}{\emph{International Conference on
  Learning Representations (ICLR)}}.
\newblock
\urldef\tempurl%
\url{https://openreview.net/forum?id=rkcQFMZRb}
\showURL{%
\tempurl}


\bibitem[Bamler(2022)]%
        {constriction}
\bibfield{author}{\bibinfo{person}{Robert Bamler}.}
  \bibinfo{year}{2022}\natexlab{}.
\newblock \bibinfo{title}{{Understanding Entropy Coding With Asymmetric Numeral
  Systems (ANS): a Statistician's Perspective}}.
\newblock
\newblock
\urldef\tempurl%
\url{https://doi.org/10.48550/arXiv.2201.01741}
\showDOI{\tempurl}
\showeprint[arxiv]{2201.01741}


\bibitem[Blau and Michaeli(2019)]%
        {rdp_tradeoff}
\bibfield{author}{\bibinfo{person}{Yochai Blau} {and} \bibinfo{person}{Tomer
  Michaeli}.} \bibinfo{year}{2019}\natexlab{}.
\newblock \showarticletitle{{Rethinking Lossy Compression: The
  Rate-Distortion-Perception Tradeoff}}. In
  \bibinfo{booktitle}{\emph{International Conference on Machine Learning
  (ICML)}} \emph{(\bibinfo{series}{Proceedings of Machine Learning Research},
  Vol.~\bibinfo{volume}{97})}. \bibinfo{publisher}{PMLR},
  \bibinfo{pages}{675--685}.
\newblock
\urldef\tempurl%
\url{https://proceedings.mlr.press/v97/blau19a.html}
\showURL{%
\tempurl}


\bibitem[Boer~Bohan(2025)]%
        {taehv}
\bibfield{author}{\bibinfo{person}{Ollin Boer~Bohan}.}
  \bibinfo{year}{2025}\natexlab{}.
\newblock \bibinfo{title}{{TAEHV: Tiny AutoEncoder for Hunyuan Video}}.
\newblock \bibinfo{howpublished}{Software}.
\newblock
\urldef\tempurl%
\url{https://github.com/madebyollin/taehv}
\showURL{%
\tempurl}


\bibitem[Chen et~al\mbox{.}(2026)]%
        {ecovideo}
\bibfield{author}{\bibinfo{person}{Jiayu Chen}, \bibinfo{person}{Hengyi Zhang},
  \bibinfo{person}{Maoliang Li}, \bibinfo{person}{Minyu Li},
  \bibinfo{person}{Zihao Zheng}, \bibinfo{person}{Xuanzhe Liu},
  \bibinfo{person}{Guojie Luo}, {and} \bibinfo{person}{Xiang Chen}.}
  \bibinfo{year}{2026}\natexlab{}.
\newblock \showarticletitle{{EcoVideo: Entropy-Orchestrated Video Generation
  Paradigm in Cloud-Edge Dynamics}}. In \bibinfo{booktitle}{\emph{Computer
  Vision -- ECCV 2026}}. \bibinfo{publisher}{Springer Nature Switzerland},
  \bibinfo{pages}{663--679}.
\newblock
\urldef\tempurl%
\url{https://doi.org/10.1007/978-3-032-37095-2_36}
\showDOI{\tempurl}


\bibitem[Choi et~al\mbox{.}(2026)]%
        {speculative_forcing}
\bibfield{author}{\bibinfo{person}{Hyunwook Choi}, \bibinfo{person}{Seungryong
  Kim}, \bibinfo{person}{Dongyoon Han}, {and} \bibinfo{person}{Sangdoo Yun}.}
  \bibinfo{year}{2026}\natexlab{}.
\newblock \bibinfo{title}{{Speculative Forcing for Efficient Autoregressive
  Video Generation}}.
\newblock
\newblock
\urldef\tempurl%
\url{https://doi.org/10.48550/arXiv.2610.22347}
\showDOI{\tempurl}
\showeprint[arxiv]{2610.22347}


\bibitem[Cuervo et~al\mbox{.}(2015)]%
        {kahawai}
\bibfield{author}{\bibinfo{person}{Eduardo Cuervo}, \bibinfo{person}{Alec
  Wolman}, \bibinfo{person}{Landon~P. Cox}, \bibinfo{person}{Kiron Lebeck},
  \bibinfo{person}{Ali Razeen}, \bibinfo{person}{Stefan Saroiu}, {and}
  \bibinfo{person}{Madanlal Musuvathi}.} \bibinfo{year}{2015}\natexlab{}.
\newblock \showarticletitle{{Kahawai: High-Quality Mobile Gaming Using GPU
  Offload}}. In \bibinfo{booktitle}{\emph{ACM International Conference on
  Mobile Systems, Applications, and Services (MobiSys)}}.
  \bibinfo{publisher}{ACM}, \bibinfo{pages}{121--135}.
\newblock
\urldef\tempurl%
\url{https://doi.org/10.1145/2742647.2742657}
\showDOI{\tempurl}


\bibitem[Ghafoorian et~al\mbox{.}(2026)]%
        {mobilewan}
\bibfield{author}{\bibinfo{person}{Mohsen Ghafoorian}, \bibinfo{person}{Denis
  Korzhenkov}, \bibinfo{person}{Adil Karjauv}, \bibinfo{person}{Ioannis
  Lelekas}, \bibinfo{person}{Noor Fathima}, \bibinfo{person}{Spyridon Stasis},
  \bibinfo{person}{Hanno Ackermann}, \bibinfo{person}{Boris van Breugel},
  \bibinfo{person}{Markus Nagel}, \bibinfo{person}{Fatih Porikli},
  \bibinfo{person}{Animesh Karnewar}, {and} \bibinfo{person}{Amirhossein
  Habibian}.} \bibinfo{year}{2026}\natexlab{}.
\newblock \showarticletitle{{MobileWan: Closing the Quality Gap for Mobile
  Video Diffusion}}. In \bibinfo{booktitle}{\emph{Advances in Neural
  Information Processing Systems (NeurIPS)}}.
\newblock
\urldef\tempurl%
\url{https://qualcomm-ai-research.github.io/MobileWan/}
\showURL{%
\tempurl}
\newblock
\shownote{Accepted for publication}.


\bibitem[Hu et~al\mbox{.}(2022)]%
        {lora}
\bibfield{author}{\bibinfo{person}{Edward~J. Hu}, \bibinfo{person}{Yelong
  Shen}, \bibinfo{person}{Phillip Wallis}, \bibinfo{person}{Zeyuan Allen-Zhu},
  \bibinfo{person}{Yuanzhi Li}, \bibinfo{person}{Shean Wang},
  \bibinfo{person}{Lu Wang}, {and} \bibinfo{person}{Weizhu Chen}.}
  \bibinfo{year}{2022}\natexlab{}.
\newblock \showarticletitle{{LoRA: Low-Rank Adaptation of Large Language
  Models}}. In \bibinfo{booktitle}{\emph{International Conference on Learning
  Representations (ICLR)}}.
\newblock
\urldef\tempurl%
\url{https://openreview.net/forum?id=nZeVKeeFYf9}
\showURL{%
\tempurl}


\bibitem[Hu and Zhang(2026)]%
        {sdvg_spec_decoding_ar_video}
\bibfield{author}{\bibinfo{person}{Yuezhou Hu} {and} \bibinfo{person}{Jintao
  Zhang}.} \bibinfo{year}{2026}\natexlab{}.
\newblock \bibinfo{title}{{Speculative Decoding for Autoregressive Video
  Generation}}.
\newblock
\newblock
\urldef\tempurl%
\url{https://doi.org/10.48550/arXiv.2604.17397}
\showDOI{\tempurl}
\showeprint[arxiv]{2604.17397}


\bibitem[Huang et~al\mbox{.}(2025)]%
        {selfforcing}
\bibfield{author}{\bibinfo{person}{Xun Huang}, \bibinfo{person}{Zhengqi Li},
  \bibinfo{person}{Guande He}, \bibinfo{person}{Mingyuan Zhou}, {and}
  \bibinfo{person}{Eli Shechtman}.} \bibinfo{year}{2025}\natexlab{}.
\newblock \showarticletitle{{Self Forcing: Bridging the Train-Test Gap in
  Autoregressive Video Diffusion}}. In \bibinfo{booktitle}{\emph{Advances in
  Neural Information Processing Systems (NeurIPS)}}, Vol.~\bibinfo{volume}{38}.
  \bibinfo{publisher}{Neural Information Processing Systems Foundation, Inc.
  (NeurIPS)}, \bibinfo{pages}{185411--185436}.
\newblock
\urldef\tempurl%
\url{https://doi.org/10.52202/085713-5576}
\showDOI{\tempurl}


\bibitem[Huang et~al\mbox{.}(2026)]%
        {spec_sampling_interactive_video}
\bibfield{author}{\bibinfo{person}{Yubo Huang}, \bibinfo{person}{Yuxuan Zhang},
  \bibinfo{person}{Weiqiang Wang}, \bibinfo{person}{Jiaming Liu},
  \bibinfo{person}{Sirui Zhao}, {and} \bibinfo{person}{Enhong Chen}.}
  \bibinfo{year}{2026}\natexlab{}.
\newblock \bibinfo{title}{{Speculative Sampling in Interactive Video
  Generation}}.
\newblock
\newblock
\urldef\tempurl%
\url{https://doi.org/10.48550/arXiv.2610.20556}
\showDOI{\tempurl}
\showeprint[arxiv]{2610.20556}


\bibitem[Huang et~al\mbox{.}(2024)]%
        {vbench}
\bibfield{author}{\bibinfo{person}{Ziqi Huang}, \bibinfo{person}{Yinan He},
  \bibinfo{person}{Jiashuo Yu}, \bibinfo{person}{Fan Zhang},
  \bibinfo{person}{Chenyang Si}, \bibinfo{person}{Yuming Jiang},
  \bibinfo{person}{Yuanhan Zhang}, \bibinfo{person}{Tianxing Wu},
  \bibinfo{person}{Qingyang Jin}, \bibinfo{person}{Nattapol Chanpaisit},
  \bibinfo{person}{Yaohui Wang}, \bibinfo{person}{Xinyuan Chen},
  \bibinfo{person}{Limin Wang}, \bibinfo{person}{Dahua Lin},
  \bibinfo{person}{Yu Qiao}, {and} \bibinfo{person}{Ziwei Liu}.}
  \bibinfo{year}{2024}\natexlab{}.
\newblock \showarticletitle{{VBench: Comprehensive Benchmark Suite for Video
  Generative Models}}. In \bibinfo{booktitle}{\emph{IEEE/CVF Conference on
  Computer Vision and Pattern Recognition (CVPR)}}. \bibinfo{publisher}{IEEE},
  \bibinfo{pages}{21807--21818}.
\newblock
\urldef\tempurl%
\url{https://doi.org/10.1109/cvpr52733.2024.02060}
\showDOI{\tempurl}


\bibitem[Ke et~al\mbox{.}(2021)]%
        {musiq}
\bibfield{author}{\bibinfo{person}{Junjie Ke}, \bibinfo{person}{Qifei Wang},
  \bibinfo{person}{Yilin Wang}, \bibinfo{person}{Peyman Milanfar}, {and}
  \bibinfo{person}{Feng Yang}.} \bibinfo{year}{2021}\natexlab{}.
\newblock \showarticletitle{{MUSIQ: Multi-scale Image Quality Transformer}}. In
  \bibinfo{booktitle}{\emph{IEEE/CVF International Conference on Computer
  Vision (ICCV)}}. \bibinfo{publisher}{IEEE}, \bibinfo{pages}{5128--5137}.
\newblock
\urldef\tempurl%
\url{https://doi.org/10.1109/iccv48922.2021.00510}
\showDOI{\tempurl}


\bibitem[Leviathan et~al\mbox{.}(2023)]%
        {specdec}
\bibfield{author}{\bibinfo{person}{Yaniv Leviathan}, \bibinfo{person}{Matan
  Kalman}, {and} \bibinfo{person}{Yossi Matias}.}
  \bibinfo{year}{2023}\natexlab{}.
\newblock \showarticletitle{{Fast Inference from Transformers via Speculative
  Decoding}}. In \bibinfo{booktitle}{\emph{International Conference on Machine
  Learning (ICML)}} \emph{(\bibinfo{series}{Proceedings of Machine Learning
  Research}, Vol.~\bibinfo{volume}{202})}. \bibinfo{publisher}{PMLR},
  \bibinfo{pages}{19274--19286}.
\newblock
\urldef\tempurl%
\url{https://proceedings.mlr.press/v202/leviathan23a.html}
\showURL{%
\tempurl}


\bibitem[Li et~al\mbox{.}(2021)]%
        {dcvc}
\bibfield{author}{\bibinfo{person}{Jiahao Li}, \bibinfo{person}{Bin Li}, {and}
  \bibinfo{person}{Yan Lu}.} \bibinfo{year}{2021}\natexlab{}.
\newblock \showarticletitle{{Deep Contextual Video Compression}}. In
  \bibinfo{booktitle}{\emph{Advances in Neural Information Processing Systems
  (NeurIPS)}}, Vol.~\bibinfo{volume}{34}. \bibinfo{pages}{18114--18125}.
\newblock
\urldef\tempurl%
\url{https://proceedings.neurips.cc/paper/2021/hash/96b250a90d3cf0868c83f8c965142d2a-Abstract.html}
\showURL{%
\tempurl}


\bibitem[Li et~al\mbox{.}(2026)]%
        {specwm}
\bibfield{author}{\bibinfo{person}{Jiaming Li}, \bibinfo{person}{Lingzhen Li},
  \bibinfo{person}{Xiaze Yang}, \bibinfo{person}{Chenyu Zhu},
  \bibinfo{person}{Kaiqi Liu}, \bibinfo{person}{Xiaotong Zhao},
  \bibinfo{person}{Songlian Li}, \bibinfo{person}{Toyota Li},
  \bibinfo{person}{Alan Zhao}, \bibinfo{person}{Haobin Zhong},
  \bibinfo{person}{Yue Ma}, {and} \bibinfo{person}{Zhiyuan Ma}.}
  \bibinfo{year}{2026}\natexlab{}.
\newblock \bibinfo{title}{{SpecWM: Turning Verification into Refinement for
  Streaming World Models}}.
\newblock
\newblock
\urldef\tempurl%
\url{https://doi.org/10.48550/arXiv.2611.26211}
\showDOI{\tempurl}
\showeprint[arxiv]{2611.26211}


\bibitem[Liu et~al\mbox{.}(2024)]%
        {cachegen}
\bibfield{author}{\bibinfo{person}{Yuhan Liu}, \bibinfo{person}{Hanchen Li},
  \bibinfo{person}{Yihua Cheng}, \bibinfo{person}{Siddhant Ray},
  \bibinfo{person}{Yuyang Huang}, \bibinfo{person}{Qizheng Zhang},
  \bibinfo{person}{Kuntai Du}, \bibinfo{person}{Jiayi Yao},
  \bibinfo{person}{Shan Lu}, \bibinfo{person}{Ganesh Ananthanarayanan},
  \bibinfo{person}{Michael Maire}, \bibinfo{person}{Henry Hoffmann},
  \bibinfo{person}{Ari Holtzman}, {and} \bibinfo{person}{Junchen Jiang}.}
  \bibinfo{year}{2024}\natexlab{}.
\newblock \showarticletitle{{CacheGen: KV Cache Compression and Streaming for
  Fast Large Language Model Serving}}. In \bibinfo{booktitle}{\emph{Proceedings
  of the ACM SIGCOMM 2024 Conference}}. \bibinfo{publisher}{ACM},
  \bibinfo{pages}{38--56}.
\newblock
\urldef\tempurl%
\url{https://doi.org/10.1145/3651890.3672274}
\showDOI{\tempurl}


\bibitem[Mao et~al\mbox{.}(2017)]%
        {pensieve}
\bibfield{author}{\bibinfo{person}{Hongzi Mao}, \bibinfo{person}{Ravi
  Netravali}, {and} \bibinfo{person}{Mohammad Alizadeh}.}
  \bibinfo{year}{2017}\natexlab{}.
\newblock \showarticletitle{{Neural Adaptive Video Streaming with Pensieve}}.
  In \bibinfo{booktitle}{\emph{ACM SIGCOMM}}. \bibinfo{publisher}{ACM},
  \bibinfo{pages}{197--210}.
\newblock
\urldef\tempurl%
\url{https://doi.org/10.1145/3098822.3098843}
\showDOI{\tempurl}


\bibitem[Mao et~al\mbox{.}(2026)]%
        {gnvc_vd}
\bibfield{author}{\bibinfo{person}{Qi Mao}, \bibinfo{person}{Hao Cheng},
  \bibinfo{person}{Tinghan Yang}, \bibinfo{person}{Libiao Jin}, {and}
  \bibinfo{person}{Siwei Ma}.} \bibinfo{year}{2026}\natexlab{}.
\newblock \showarticletitle{{Generative Neural Video Compression via Video
  Diffusion Prior}}. In \bibinfo{booktitle}{\emph{IEEE/CVF Conference on
  Computer Vision and Pattern Recognition (CVPR)}}.
  \bibinfo{pages}{43239--43248}.
\newblock
\urldef\tempurl%
\url{https://openaccess.thecvf.com/content/CVPR2026/html/Mao_Generative_Neural_Video_Compression_via_Video_Diffusion_Prior_CVPR_2026_paper.html}
\showURL{%
\tempurl}


\bibitem[Millon(2025)]%
        {krea}
\bibfield{author}{\bibinfo{person}{Erwann Millon}.}
  \bibinfo{year}{2025}\natexlab{}.
\newblock \bibinfo{title}{{Krea Realtime 14B: Real-time Video Generation}}.
\newblock \bibinfo{howpublished}{Software}.
\newblock
\urldef\tempurl%
\url{https://github.com/krea-ai/realtime-video}
\showURL{%
\tempurl}


\bibitem[Polyak et~al\mbox{.}(2024)]%
        {moviegen}
\bibfield{author}{\bibinfo{person}{Adam Polyak}, \bibinfo{person}{Amit Zohar},
  \bibinfo{person}{Andrew Brown}, \bibinfo{person}{Andros Tjandra},
  \bibinfo{person}{Animesh Sinha}, \bibinfo{person}{Ann Lee},
  \bibinfo{person}{Apoorv Vyas}, \bibinfo{person}{Bowen Shi},
  \bibinfo{person}{Chih-Yao Ma}, \bibinfo{person}{Ching-Yao Chuang},
  \bibinfo{person}{David Yan}, \bibinfo{person}{Dhruv Choudhary},
  \bibinfo{person}{Dingkang Wang}, \bibinfo{person}{Geet Sethi},
  \bibinfo{person}{Guan Pang}, \bibinfo{person}{Haoyu Ma},
  \bibinfo{person}{Ishan Misra}, \bibinfo{person}{Ji Hou},
  \bibinfo{person}{Jialiang Wang}, \bibinfo{person}{Kiran Jagadeesh},
  \bibinfo{person}{Kunpeng Li}, \bibinfo{person}{Luxin Zhang},
  \bibinfo{person}{Mannat Singh}, \bibinfo{person}{Mary Williamson},
  \bibinfo{person}{Matt Le}, \bibinfo{person}{Matthew Yu},
  \bibinfo{person}{Mitesh~Kumar Singh}, \bibinfo{person}{Peizhao Zhang},
  \bibinfo{person}{Peter Vajda}, \bibinfo{person}{Quentin Duval},
  \bibinfo{person}{Rohit Girdhar}, \bibinfo{person}{Roshan Sumbaly},
  \bibinfo{person}{Sai~Saketh Rambhatla}, \bibinfo{person}{Sam Tsai},
  \bibinfo{person}{Samaneh Azadi}, \bibinfo{person}{Samyak Datta},
  \bibinfo{person}{Sanyuan Chen}, \bibinfo{person}{Sean Bell},
  \bibinfo{person}{Sharadh Ramaswamy}, \bibinfo{person}{Shelly Sheynin},
  \bibinfo{person}{Siddharth Bhattacharya}, \bibinfo{person}{Simran Motwani},
  \bibinfo{person}{Tao Xu}, \bibinfo{person}{Tianhe Li},
  \bibinfo{person}{Tingbo Hou}, \bibinfo{person}{Wei-Ning Hsu},
  \bibinfo{person}{Xi Yin}, \bibinfo{person}{Xiaoliang Dai},
  \bibinfo{person}{Yaniv Taigman}, \bibinfo{person}{Yaqiao Luo},
  \bibinfo{person}{Yen-Cheng Liu}, \bibinfo{person}{Yi-Chiao Wu},
  \bibinfo{person}{Yue Zhao}, \bibinfo{person}{Yuval Kirstain},
  \bibinfo{person}{Zecheng He}, \bibinfo{person}{Zijian He},
  \bibinfo{person}{Albert Pumarola}, \bibinfo{person}{Ali Thabet},
  \bibinfo{person}{Artsiom Sanakoyeu}, \bibinfo{person}{Arun Mallya},
  \bibinfo{person}{Baishan Guo}, \bibinfo{person}{Boris Araya},
  \bibinfo{person}{Breena Kerr}, \bibinfo{person}{Carleigh Wood},
  \bibinfo{person}{Ce Liu}, \bibinfo{person}{Cen Peng},
  \bibinfo{person}{Dimitry Vengertsev}, \bibinfo{person}{Edgar Schonfeld},
  \bibinfo{person}{Elliot Blanchard}, \bibinfo{person}{Felix Juefei-Xu},
  \bibinfo{person}{Fraylie Nord}, \bibinfo{person}{Jeff Liang},
  \bibinfo{person}{John Hoffman}, \bibinfo{person}{Jonas Kohler},
  \bibinfo{person}{Kaolin Fire}, \bibinfo{person}{Karthik Sivakumar},
  \bibinfo{person}{Lawrence Chen}, \bibinfo{person}{Licheng Yu},
  \bibinfo{person}{Luya Gao}, \bibinfo{person}{Markos Georgopoulos},
  \bibinfo{person}{Rashel Moritz}, \bibinfo{person}{Sara~K. Sampson},
  \bibinfo{person}{Shikai Li}, \bibinfo{person}{Simone Parmeggiani},
  \bibinfo{person}{Steve Fine}, \bibinfo{person}{Tara Fowler},
  \bibinfo{person}{Vladan Petrovic}, {and} \bibinfo{person}{Yuming Du}.}
  \bibinfo{year}{2024}\natexlab{}.
\newblock \bibinfo{title}{{Movie Gen: A Cast of Media Foundation Models}}.
\newblock
\newblock
\urldef\tempurl%
\url{https://doi.org/10.48550/arXiv.2410.13720}
\showDOI{\tempurl}
\showeprint[arxiv]{2410.13720}


\bibitem[Riiser et~al\mbox{.}(2013)]%
        {hsdpa}
\bibfield{author}{\bibinfo{person}{Haakon Riiser}, \bibinfo{person}{Paul
  Vigmostad}, \bibinfo{person}{Carsten Griwodz}, {and} \bibinfo{person}{Pål
  Halvorsen}.} \bibinfo{year}{2013}\natexlab{}.
\newblock \showarticletitle{{Commute path bandwidth traces from 3G networks:
  analysis and applications}}. In \bibinfo{booktitle}{\emph{ACM Multimedia
  Systems Conference (MMSys)}}. \bibinfo{publisher}{ACM},
  \bibinfo{pages}{114--118}.
\newblock
\urldef\tempurl%
\url{https://doi.org/10.1145/2483977.2483991}
\showDOI{\tempurl}


\bibitem[Sivaraman et~al\mbox{.}(2024)]%
        {gemino}
\bibfield{author}{\bibinfo{person}{Vibhaalakshmi Sivaraman},
  \bibinfo{person}{Pantea Karimi}, \bibinfo{person}{Vedantha Venkatapathy},
  \bibinfo{person}{Mehrdad Khani}, \bibinfo{person}{Sadjad Fouladi},
  \bibinfo{person}{Mohammad Alizadeh}, \bibinfo{person}{Frédo Durand}, {and}
  \bibinfo{person}{Vivienne Sze}.} \bibinfo{year}{2024}\natexlab{}.
\newblock \showarticletitle{{Gemino: Practical and Robust Neural Compression
  for Video Conferencing}}. In \bibinfo{booktitle}{\emph{USENIX Symposium on
  Networked Systems Design and Implementation (NSDI)}}.
  \bibinfo{publisher}{USENIX Association}, \bibinfo{pages}{569--590}.
\newblock
\urldef\tempurl%
\url{https://www.usenix.org/conference/nsdi24/presentation/sivaraman}
\showURL{%
\tempurl}


\bibitem[{Wan Team} et~al\mbox{.}(2025)]%
        {wan}
\bibfield{author}{\bibinfo{person}{{Wan Team}}, \bibinfo{person}{Ang Wang},
  \bibinfo{person}{Baole Ai}, \bibinfo{person}{Bin Wen},
  \bibinfo{person}{Chaojie Mao}, \bibinfo{person}{Chen-Wei Xie},
  \bibinfo{person}{Di Chen}, \bibinfo{person}{Feiwu Yu},
  \bibinfo{person}{Haiming Zhao}, \bibinfo{person}{Jianxiao Yang},
  \bibinfo{person}{Jianyuan Zeng}, \bibinfo{person}{Jiayu Wang},
  \bibinfo{person}{Jingfeng Zhang}, \bibinfo{person}{Jingren Zhou},
  \bibinfo{person}{Jinkai Wang}, \bibinfo{person}{Jixuan Chen},
  \bibinfo{person}{Kai Zhu}, \bibinfo{person}{Kang Zhao}, \bibinfo{person}{Keyu
  Yan}, \bibinfo{person}{Lianghua Huang}, \bibinfo{person}{Mengyang Feng},
  \bibinfo{person}{Ningyi Zhang}, \bibinfo{person}{Pandeng Li},
  \bibinfo{person}{Pingyu Wu}, \bibinfo{person}{Ruihang Chu},
  \bibinfo{person}{Ruili Feng}, \bibinfo{person}{Shiwei Zhang},
  \bibinfo{person}{Siyang Sun}, \bibinfo{person}{Tao Fang},
  \bibinfo{person}{Tianxing Wang}, \bibinfo{person}{Tianyi Gui},
  \bibinfo{person}{Tingyu Weng}, \bibinfo{person}{Tong Shen},
  \bibinfo{person}{Wei Lin}, \bibinfo{person}{Wei Wang}, \bibinfo{person}{Wei
  Wang}, \bibinfo{person}{Wenmeng Zhou}, \bibinfo{person}{Wente Wang},
  \bibinfo{person}{Wenting Shen}, \bibinfo{person}{Wenyuan Yu},
  \bibinfo{person}{Xianzhong Shi}, \bibinfo{person}{Xiaoming Huang},
  \bibinfo{person}{Xin Xu}, \bibinfo{person}{Yan Kou}, \bibinfo{person}{Yangyu
  Lv}, \bibinfo{person}{Yifei Li}, \bibinfo{person}{Yijing Liu},
  \bibinfo{person}{Yiming Wang}, \bibinfo{person}{Yingya Zhang},
  \bibinfo{person}{Yitong Huang}, \bibinfo{person}{Yong Li},
  \bibinfo{person}{You Wu}, \bibinfo{person}{Yu Liu}, \bibinfo{person}{Yulin
  Pan}, \bibinfo{person}{Yun Zheng}, \bibinfo{person}{Yuntao Hong},
  \bibinfo{person}{Yupeng Shi}, \bibinfo{person}{Yutong Feng},
  \bibinfo{person}{Zeyinzi Jiang}, \bibinfo{person}{Zhen Han},
  \bibinfo{person}{Zhi-Fan Wu}, {and} \bibinfo{person}{Ziyu Liu}.}
  \bibinfo{year}{2025}\natexlab{}.
\newblock \bibinfo{title}{{Wan: Open and Advanced Large-Scale Video Generative
  Models}}.
\newblock
\newblock
\urldef\tempurl%
\url{https://doi.org/10.48550/arXiv.2503.20314}
\showDOI{\tempurl}
\showeprint[arxiv]{2503.20314}


\bibitem[Wiegand et~al\mbox{.}(2003)]%
        {h264_overview}
\bibfield{author}{\bibinfo{person}{Thomas Wiegand}, \bibinfo{person}{Gary~J.
  Sullivan}, \bibinfo{person}{Gisle Bj{\o}ntegaard}, {and}
  \bibinfo{person}{Ajay Luthra}.} \bibinfo{year}{2003}\natexlab{}.
\newblock \showarticletitle{{Overview of the H.264/AVC video coding standard}}.
\newblock \bibinfo{journal}{\emph{IEEE Transactions on Circuits and Systems for
  Video Technology}} \bibinfo{volume}{13}, \bibinfo{number}{7}
  (\bibinfo{year}{2003}), \bibinfo{pages}{560--576}.
\newblock
\urldef\tempurl%
\url{https://doi.org/10.1109/tcsvt.2003.815165}
\showDOI{\tempurl}


\bibitem[Xia et~al\mbox{.}(2026)]%
        {slackserve}
\bibfield{author}{\bibinfo{person}{Yifei Xia}, \bibinfo{person}{Hao Yuan},
  \bibinfo{person}{Suhan Ling}, \bibinfo{person}{Haoran Sun},
  \bibinfo{person}{Hanke Zhang}, \bibinfo{person}{Xupeng Miao},
  \bibinfo{person}{Fangcheng Fu}, {and} \bibinfo{person}{Bin Cui}.}
  \bibinfo{year}{2026}\natexlab{}.
\newblock \bibinfo{title}{{Adaptive Resource Management and Quality Control for
  Streaming Video Generation}}.
\newblock
\newblock
\urldef\tempurl%
\url{https://doi.org/10.48550/arXiv.2606.15319}
\showDOI{\tempurl}
\showeprint[arxiv]{2606.15319}


\bibitem[Xie et~al\mbox{.}(2025)]%
        {ec_diff}
\bibfield{author}{\bibinfo{person}{Jiajian Xie}, \bibinfo{person}{Shengyu
  Zhang}, \bibinfo{person}{Zhou Zhao}, \bibinfo{person}{Fan Wu}, {and}
  \bibinfo{person}{Fei Wu}.} \bibinfo{year}{2025}\natexlab{}.
\newblock \bibinfo{title}{{EC-Diff: Fast and High-Quality Edge-Cloud
  Collaborative Inference for Diffusion Models}}.
\newblock
\newblock
\urldef\tempurl%
\url{https://doi.org/10.48550/arXiv.2507.11980}
\showDOI{\tempurl}
\showeprint[arxiv]{2507.11980}


\bibitem[Yan et~al\mbox{.}(2024)]%
        {hybrid_sd}
\bibfield{author}{\bibinfo{person}{Chenqian Yan}, \bibinfo{person}{Songwei
  Liu}, \bibinfo{person}{Hongjian Liu}, \bibinfo{person}{Xurui Peng},
  \bibinfo{person}{Xiaojian Wang}, \bibinfo{person}{Fangmin Chen},
  \bibinfo{person}{Lean Fu}, {and} \bibinfo{person}{Xing Mei}.}
  \bibinfo{year}{2024}\natexlab{}.
\newblock \bibinfo{title}{{Hybrid SD: Edge-Cloud Collaborative Inference for
  Stable Diffusion Models}}.
\newblock
\newblock
\urldef\tempurl%
\url{https://doi.org/10.48550/arXiv.2408.06646}
\showDOI{\tempurl}
\showeprint[arxiv]{2408.06646}


\bibitem[Yan et~al\mbox{.}(2020)]%
        {puffer_fugu}
\bibfield{author}{\bibinfo{person}{Francis~Y. Yan}, \bibinfo{person}{Hudson
  Ayers}, \bibinfo{person}{Chenzhi Zhu}, \bibinfo{person}{Sadjad Fouladi},
  \bibinfo{person}{James Hong}, \bibinfo{person}{Keyi Zhang},
  \bibinfo{person}{Philip Levis}, {and} \bibinfo{person}{Keith Winstein}.}
  \bibinfo{year}{2020}\natexlab{}.
\newblock \showarticletitle{{Learning in situ: a randomized experiment in video
  streaming}}. In \bibinfo{booktitle}{\emph{USENIX Symposium on Networked
  Systems Design and Implementation (NSDI)}}. \bibinfo{publisher}{USENIX
  Association}, \bibinfo{pages}{495--511}.
\newblock
\urldef\tempurl%
\url{https://www.usenix.org/conference/nsdi20/presentation/yan}
\showURL{%
\tempurl}


\bibitem[Yin et~al\mbox{.}(2025)]%
        {causvid}
\bibfield{author}{\bibinfo{person}{Tianwei Yin}, \bibinfo{person}{Qiang Zhang},
  \bibinfo{person}{Richard Zhang}, \bibinfo{person}{William~T. Freeman},
  \bibinfo{person}{Frédo Durand}, \bibinfo{person}{Eli Shechtman}, {and}
  \bibinfo{person}{Xun Huang}.} \bibinfo{year}{2025}\natexlab{}.
\newblock \showarticletitle{{From Slow Bidirectional to Fast Autoregressive
  Video Diffusion Models}}. In \bibinfo{booktitle}{\emph{IEEE/CVF Conference on
  Computer Vision and Pattern Recognition (CVPR)}}. \bibinfo{publisher}{IEEE},
  \bibinfo{pages}{22963--22974}.
\newblock
\urldef\tempurl%
\url{https://doi.org/10.1109/cvpr52734.2025.02138}
\showDOI{\tempurl}


\bibitem[Yin et~al\mbox{.}(2015)]%
        {mpc_abr}
\bibfield{author}{\bibinfo{person}{Xiaoqi Yin}, \bibinfo{person}{Abhishek
  Jindal}, \bibinfo{person}{Vyas Sekar}, {and} \bibinfo{person}{Bruno
  Sinopoli}.} \bibinfo{year}{2015}\natexlab{}.
\newblock \showarticletitle{{A Control-Theoretic Approach for Dynamic Adaptive
  Video Streaming over HTTP}}. In \bibinfo{booktitle}{\emph{ACM SIGCOMM}}.
  \bibinfo{publisher}{ACM}, \bibinfo{pages}{325--338}.
\newblock
\urldef\tempurl%
\url{https://doi.org/10.1145/2785956.2787486}
\showDOI{\tempurl}


\bibitem[Zhang et~al\mbox{.}(2018)]%
        {lpips}
\bibfield{author}{\bibinfo{person}{Richard Zhang}, \bibinfo{person}{Phillip
  Isola}, \bibinfo{person}{Alexei~A. Efros}, \bibinfo{person}{Eli Shechtman},
  {and} \bibinfo{person}{Oliver Wang}.} \bibinfo{year}{2018}\natexlab{}.
\newblock \showarticletitle{{The Unreasonable Effectiveness of Deep Features as
  a Perceptual Metric}}. In \bibinfo{booktitle}{\emph{IEEE/CVF Conference on
  Computer Vision and Pattern Recognition (CVPR)}}. \bibinfo{publisher}{IEEE},
  \bibinfo{pages}{586--595}.
\newblock
\urldef\tempurl%
\url{https://doi.org/10.1109/cvpr.2018.00068}
\showDOI{\tempurl}


\bibitem[Zhang et~al\mbox{.}(2026)]%
        {unigvc}
\bibfield{author}{\bibinfo{person}{Tianyu Zhang}, \bibinfo{person}{Shuai Huo},
  \bibinfo{person}{Dengchao Jin}, \bibinfo{person}{Hewei Liu},
  \bibinfo{person}{Meng Lei}, \bibinfo{person}{Tianwen Wu},
  \bibinfo{person}{Jiawen Gu}, \bibinfo{person}{Chao Zhou}, \bibinfo{person}{Li
  Li}, {and} \bibinfo{person}{Dong Liu}.} \bibinfo{year}{2026}\natexlab{}.
\newblock \bibinfo{title}{{Unified Generative Video Compression with
  Autoregressive and Bidirectional Video Diffusion}}.
\newblock
\newblock
\urldef\tempurl%
\url{https://doi.org/10.48550/arXiv.2610.13023}
\showDOI{\tempurl}
\showeprint[arxiv]{2610.13023}


\end{thebibliography}

\clearpage
\appendix
\setcounter{figure}{0}
\renewcommand{\thefigure}{S\arabic{figure}}
\renewcommand{\theHfigure}{supp.\arabic{figure}}
\section{Full Numerical Results}
\label{sec:appendix}

Tables~\ref{tab:rate}--\ref{tab:skip} report the rate, fidelity and outage comparisons in the main evaluation.
Bitrates are empirical entropy; fidelity is same-history LPIPS on the edge display; MUSIQ is computed on full-VAE decodes.

\begin{table}[H]
\caption{Bitrate (kbps, entropy) at matched quantization step $q$, 32 prompts. ``Full'' codes the cloud latent without prediction; ``Residual'' codes $\C-\E$. The last row is the saving of prediction under the same codec.}
\label{tab:rate}
\centering\small\setlength{\tabcolsep}{3.5pt}
\begin{tabular}{lrrrrr}
\toprule
$q$ & 0.05 & 0.1 & 0.2 & 0.4 & 0.8 \\
\midrule
Full, direct            & 2478 & 2079 & 1682 & 1286 & 879 \\
Full, DCT               & 1895 & 1501 & 1114 &  729 & 378 \\
Residual, base, direct  & 1932 & 1537 & 1156 &  793 & 503 \\
Residual, distilled, direct & 1796 & 1405 & 1023 & 658 & 333 \\
\sys{} (distilled, DCT) & \textbf{1641} & \textbf{1249} & \textbf{873} & \textbf{512} & \textbf{231} \\
\midrule
\sys{} vs.\ Full, DCT   & $-13\%$ & $-17\%$ & $-22\%$ & $-30\%$ & $-39\%$ \\
\bottomrule
\end{tabular}
\end{table}

\begin{table}[H]
\caption{Corrected video, 32 prompts. Same-history LPIPS (edge display) and MUSIQ; the cloud model alone scores MUSIQ 71.54.}
\label{tab:fidelity}
\centering\small\setlength{\tabcolsep}{3.5pt}
\begin{tabular}{llrrrrr}
\toprule
 & $q$ & 0.05 & 0.1 & 0.2 & 0.4 & 0.8 \\
\midrule
\multirow{2}{*}{LPIPS $\downarrow$} & base, direct & 0.042 & 0.043 & 0.048 & 0.072 & 0.151 \\
 & \sys & 0.042 & 0.043 & 0.048 & 0.067 & 0.119 \\
\multirow{2}{*}{MUSIQ $\uparrow$} & base, direct & 71.44 & 71.32 & 70.73 & 68.88 & 63.40 \\
 & \sys & 71.51 & 71.37 & 70.82 & 69.56 & 64.21 \\
\bottomrule
\end{tabular}
\end{table}

\begin{table}[H]
\caption{Chunks generated without a correction, 32 prompts, $q=0.1$. Short: three consecutive chunks; long: five. LPIPS averages the uncorrected chunks. MUSIQ and jump describe the full clip. Differences are absolute paired changes with 95\% bootstrap intervals.}
\label{tab:outage}
\centering\small\setlength{\tabcolsep}{3.5pt}
\begin{tabular}{llrrr}
\toprule
 & & base sampler & $\alpha{=}0.4$ & difference \\
\midrule
\multirow{3}{*}{Short} & LPIPS $\downarrow$ & 0.158 & 0.122 & $-0.036$ [$-0.051$, $-0.023$] \\
 & MUSIQ $\uparrow$ & 70.25 & 70.48 & $+0.23$ [$-0.38$, $+1.02$] \\
 & Jump & 0.989 & 1.037 & $+0.048$ [$+0.025$, $+0.072$] \\
\midrule
\multirow{3}{*}{Long} & LPIPS $\downarrow$ & 0.166 & 0.118 & $-0.047$ [$-0.065$, $-0.031$] \\
 & MUSIQ $\uparrow$ & 69.29 & 69.74 & $+0.45$ [$-0.45$, $+1.54$] \\
 & Jump & 0.983 & 1.052 & $+0.069$ [$+0.040$, $+0.102$] \\
\bottomrule
\end{tabular}
\end{table}

\begin{table}[H]
\caption{Low-rate operating points, 16 prompts (cloud MUSIQ 72.16). Key-frame baseline: the cloud latent is sent every $k$-th chunk with the same DCT codec and the base edge model generates the rest.}
\label{tab:skip}
\centering\small\setlength{\tabcolsep}{3.5pt}
\begin{tabular}{lrrrr}
\toprule
 & kbps & LPIPS $\downarrow$ & MUSIQ $\uparrow$ & Jump \\
\midrule
\sys, $q{=}0.2$              & 885 & 0.043 & 71.54 & 1.02 \\
\sys, $q{=}0.4$              & 528 & 0.060 & 70.21 & 1.03 \\
\sys, $q{=}0.8$              & 245 & 0.115 & 64.39 & 1.03 \\
\sys, skip-2, $q{=}0.4$      & 296 & 0.089 & 69.85 & 1.05 \\
\sys, skip-4, $q{=}0.4$      & 156 & 0.110 & 69.61 & 1.08 \\
\midrule
Key frame, $k{=}2$, $q{=}0.1$ & 850 & 0.099 & 70.64 & 0.98 \\
Key frame, $k{=}2$, $q{=}0.4$ & 417 & 0.114 & 69.27 & 1.02 \\
Key frame, $k{=}4$, $q{=}0.1$ & 414 & 0.149 & 70.04 & 0.98 \\
Key frame, $k{=}4$, $q{=}0.4$ & 199 & 0.153 & 69.30 & 1.01 \\
\bottomrule
\end{tabular}
\end{table}

\section{Outage and numerical drift}
\begin{figure}[H]
\centering
\includegraphics[width=\columnwidth]{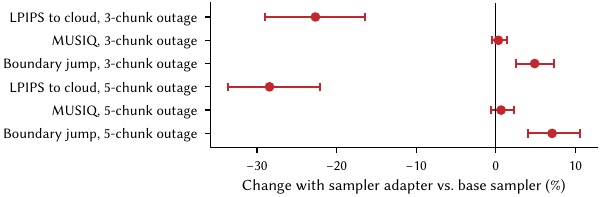}
\caption{\figtitle{Effect of the sampler adapter.} Chunks generated without a correction are 23--28\% closer to the cloud's output in LPIPS. Whole-clip MUSIQ shows no significant change, and boundary jump rises by 5--7\%. Bars show paired 95\% bootstrap intervals for percentage changes across 32 prompts.}
\label{fig:paired}
\end{figure}
\begin{figure}[H]
\centering
\includegraphics[width=\columnwidth]{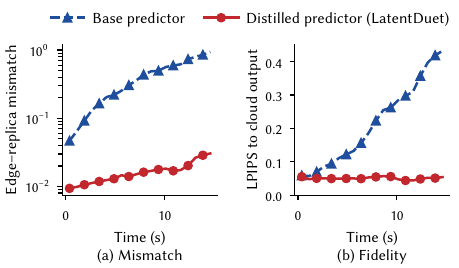}
\caption{\figtitle{Numerical drift.} When the edge and the cloud's replica use different attention kernels and no refresh is sent, the base predictor's mismatch grows until the video is unrelated to the cloud's; the distilled predictor's peaks at 3.05\% in the final chunk. 8 prompts, $q=0.1$.}
\label{fig:drift}
\end{figure}
\section{Training and inference ablations}
\textbf{The predictor is insensitive to loss form, seed and data size.}
Predictor ablations run for 2000 steps and are compared on 16 held-out teacher videos.
At $q=0.1$ three seeds lower the residual rate by 11.4\%, 11.1\% and 11.3\%; replacing the $L_1$ loss with $L_2$ gives 11.2\%, and training on a quarter of the teacher videos (239) gives 11.1\%, both within the spread of the seeds.
Full fine-tuning gives 10.4\%, slightly worse than the adapter at the same number of steps.
A new cloud model would thus need only a few hundred teacher videos and a low-rank adapter.

\textbf{For the sampler, the adapter scale matters more than the loss.}
We retrain the sampler for 3000 steps with a second seed, without the LPIPS term and without the high-frequency term, and evaluate each at $\alpha=1$ and $0.4$ on eight held-out videos.
At $\alpha=1$ every variant loses 4--13 MUSIQ at cold start; at $\alpha=0.4$ none loses quality and all bring outage chunks 9--15\% closer to the cloud.
Without the high-frequency term the sampler blurs: at $\alpha=1$ its latents keep 56\% of the cloud's high-frequency energy, and at $\alpha=0.4$ still only 74\%, which MUSIQ does not reveal.
We cannot rank the loss terms at $\alpha=0.4$ by closeness to the cloud: two seeds of the same configuration differ ($-8.6\%$ vs.\ $-14.1\%$) by as much as the variants do.

\textbf{Edge steps matter little.}
With the base predictor, one, two and four edge denoising steps give 1565, 1544 and 1423\kbps{} at $q=0.1$, although the four-step edge model alone matches the cloud's MUSIQ.
The gap between the two models is one of content, not of sampling accuracy, which is why we close it by distillation and not by edge compute.

\end{document}